# Photoluminescence from quaternary layered metal chalcophosphates under deep UV excitation

Rahul Rao,[1]* Ryan P. Siebenaller,[1,2] Michael A. Susner[1]

[1]Foundational Technologies Directorate, Air Force Research Laboratory, Wright-Patterson AFB, OH, 45433 United States

[2]Department of Materials Science, The Ohio State University, Columbus, OH, 43210, United States

*Correspondence – rahul.rao.2@us.af.mil

## Abstract

Bimetallic layered metal chalcophosphates (MCPs) contain a diverse family of functional materials, many of which possess wide band gaps whose photophysical properties have not been characterized in detail. In this study, we measured the photoluminescence (PL) emission from $CuInP_2S_6$, $AgInP_2S_6$, $AgScP_2S_6$, and $CuScP_2S_6$ using a high energy (248.6 nm) deep UV excitation. At room temperature, we observed broad and structured PL emission bands which contain several peaks corresponding to band edge emission (between 2.6 and 2.9 eV) as well as PL emission from high energy (3.1 – 3.5 eV) and defect states (~2.2 eV). A comparison between the shapes of the emission bands revealed the PL to be dominated by the trivalent $In^{3+}$ and $Sc^{3+}$ cations. The band edge emission peaks exhibit a linear laser power dependence, while the low energy peak around 2.2 eV exhibits a sub-linear laser power dependence characteristic of lattice defects. The richness of the PL spectra from the bimetallic MCPs was revealed by the use of high energy excitation, showing the potential for tunability by controlling the type of metal cation in the lattice.

## Introduction

Layered metal chalcophosphates (MCPs) comprise a structurally diverse family of ternary and quaternary materials with the general chemical formula $M_1M_2P_2X_6$ (where M is a metal and X = S, Se).[1,2] The wide variety of metal ions (alkali, transition, coinage and rare earth) that can be incorporated into the MCP structure endows them with functional properties that include (anti)ferroelectricity, (anti)ferromagnetism, high ionic mobilities, and superconductivity under high pressures.[1,3,4] Additionally, the persistence of many of their properties in the ultrathin (i.e. few-layer) limit and exciting quasiparticle behaviors involving electrons, phonons, excitons, and magnons have propelled MCPs to the forefront of solid-state materials research for next generation quantum technologies.[5–7]

The band gaps of the MCPs synthesized to date span a wide range (~1 – 3.5 eV) from the near infrared (IR) to the ultraviolet (UV).[1,2] The energy of the gap depends on the metal ions and the chalcogen in the lattice, with the S-based compounds generally possessing larger band gaps than the Se-based MCPs. A number of photoluminescence (PL) studies have been reported, with the vast majority focusing on the band edge and defect emission in monometallic MCPs[8–10] while investigations on bimetallic MCPs remain scarce. The wide band gaps of some of the bimetallic MCPs (for example, $CuInP_2S_6$, $AgInP_2S_6$, $AgScP_2S_6$, $CuScP_2S_6$, and $In_{4/3}P_2S_6$, with band gaps ranging from 2.6 – 2.8 eV) makes it particularly challenging to characterize their PL emission properties due to the necessity of using high energy UV photoexcitation. A systematic investigation of the PL emission properties of bimetallic MCPs is therefore essential for utilizing them in optoelectronics applications.

In this study, we used a deep UV (DUV) excitation at 248.6 nm (5 eV), an energy that is much higher than the band gaps of MCPs, to excite PL emission from single crystals of several bimetallic compounds – $CuInP_2S_6$, $AgInP_2S_6$, $AgScP_2S_6$, and $CuScP_2S_6$. This combination of compounds allowed us to study the effect of both metal cations M1 ($Cu^+$ vs. $Ag^+$) and M2 ($In^{3+}$ vs. $Sc^{3+}$) on the band edge emission characteristics of these wide band gap MCPs. Our measurements revealed a heavy dependence of the shape and energy of the PL emission curves on the trivalent In and Sc cations; we explain these results on the basis of ligand-metal charge transfer (LMCT) between the S atoms and the $In^{3+}$/$Sc^{3+}$ ions.

## Experimental

### Crystal synthesis and characterization

We performed synthesis of these materials using two general techniques: vapor transport growth [May JAP 128 051101 (2020)] and flux growth [Chica Inorg Chem 60(6) 3502-3513 (2021)]. We utilized the former method to synthesize $AgScP_2S_6$ and $CuInP_2S_6$. Here, we combined stoichiometric (1:1) quantities of the metals (pellets, Alfa Aesar, 99.9+%) in an arc melter and homogenized them through repeated heating and cooling cycles. We then pulverized the material in a percussion mortar and pestle and loaded the small metal bits into a 14 mm ID/19 mm OD ampoule along with sulfur (Alfa Aesar 99.999%) and P (Alfa Aesar 99.999+%) in stoichiometric quantities to form a 5 g total charge (to promote crystal growth we added ~10% excess P)[1]. We added ~100 mg $I_2$ to the 20 cm long ampoule and sealed under vacuum after several purge/seal cycles with UHP Ar gas. We then placed the ampoule in a furnace, ramped to ~$730^oC$ at $30^oC$/hr, held at that temperature for 100 hrs, and then cooled to room temperature at ~$20^oC$/hr. For the latter synthesis approach ($CuScP_2S_6$ and $AgInP_2S_6$), we combined the metallic components with a $P_2S_5$ flux (pre-synthesized from the elements for 1 day at ~$330^oC$) in the ratio of 1:1:3 for M1:M2:$P_2S_5$. We placed this mixture in a 5 mL Canfield crucible set [https://lspceramics.com/canfield-crucible-sets-2/] which we subsequently inserted into a quartz ampoule. We sealed this ampoule, after multiple purging cycles, under 1/3 atm of UHP Ar. We then placed the sealed assembly into a box furnace, heated to $650^oC$ at $20^oC$/hr, held at that temperature for 12 h, and cooled to $350^oC$ at $6^oC$/hr where we removed the assembly from the furnace and centrifugally decanted the flux through the alumina frit. We removed any excess flux from the crystal surfaces with a warm ($50^oC$) isopropanol solution.

We checked the chemical compositions with a Hitachi TM 4000 Plus mated with Oxford Aztec One Xplore30 Compact EDS system; all compositions proved to be stoichiometric, within error. We probed the structure via XRD using a Malvern Panalytical Empyrean X-ray Diffractometer using Cu $k_\alpha$ radiation together with a two-bounce Ge (220) monochromator. We performed these measurements off of a crystal face in order to obtain the layer spacing (i.e. the sum of one lamella plus one van der Waals gap).

## UV-Vis reflectance

We collected UV-Vis optical reflectance spectra from the single crystals with a Craic microspectrophotometer. The spectra were collected between 200 - 800 nm by focusing the excitation light from a xenon lamp onto the samples (placed on a silicon substrate) through a 74x magnification objective lens. We took over a dozen spectra at different spots from each crystal and averaged these for our analysis. We converted the averaged reflectance spectra into Tauc plots using the Kubelka-Munk function,[11] followed by estimating of the bandgaps by measuring the tangents (in Origin Pro) to the curves following the method described in Ref. 12.

## DUV PL measurements

We collected DUV PL spectra from the single crystals using a deep-UV Raman/PL microscope (Photon Systems DUV Raman PL 200). For the DUV PL measurements, the single crystal samples were excited with the 248.6-nm excitation from a NeCu laser, operating at 40 Hz with a pulse width of 40 μs. We collected UV PL spectra using 200 pulses at 40 Hz. Spectra were collected from at least half a dozen spots from each crystal and averaged them for Lorentzian lineshape curve fitting analysis, which we performed in Igor Pro. We collected the power dependent spectra by varying the laser current (between 8 – 20 A), which produced average pulse energies between 0.2 and 4.6 μJ. We collected temperature-dependent PL spectra using an Instec HCS302GXY liquid nitrogen-cooled cell equipped with a UV-compatible $BaF_2$ window. The crystals were loaded into the cell and then evacuated it down to 100 mTorr using a roughing pump. We collected spectra at 25 K increments between 85 K and 298 K. At each temperature, we waited for 3-5 minutes for the system to equilibrate before collecting the emission spectra.

# Results and Discussion

The optoelectronic properties of the MCPs originate from their lamellar structure, wherein each lamella consists of a crystalline $[P_2X_6]^{4-}$ framework formed by covalently bonded P and S atoms. **Figure 1a** shows a schematic side (left) and top (right) view of the $M_1M_2P_2X_6$ structure. Within this framework, the P-P bonds take up 1/3 of the octahedral sites and are aligned parallel to the stacking direction (usually the $c*$ axis), and metal cations occupy the remaining 2/3 of the octahedral sites. This arrangement of P and S atoms and metal ions results in a substantial overlap between the atomic orbitals, which in turn directly affects the optical transitions involved in photoexcitation and emission.[4,13,14] The transitions were first described in a semi-empirical model for monometallic MCPs by Khumalo and Hughes.[13] In this model, the valence band is dominated by S 3*p* and P 3*p* orbitals in the $P_2S_6$ network. These ligand *p* orbital states define the top of the valence band, i.e. the highest occupied molecular orbital (HOMO). Since the metal cations are located inside $S_6$ octahedra, the octahedral crystal field splits the degenerate metal 3*d* states into discrete higher ($e_g$) and lower ($t_{2g}$) energy levels, with the Fermi level lying in between. At higher energies, the lowest unoccupied molecular orbital (LUMO) band is composed of the 3*p* antibonding orbitals, while the S bonding and antibonding orbitals and the metal 4*s* and 4*p* states form the highest energy levels in the conduction band. Above-gap photoexcitation directly excites electrons from the ligand 3*p* orbitals in the HOMO band into the partially filled LUMO band through LMCT, and emission occurs through radiative decay from these charge-transfer states. This model has been used to understand and interpret the photo absorbance/reflectance and emission spectra from a number of monometallic MCPs,[4,8,14–21] and, in the following, we use this model to explain our PL emission results from bimetallic MCPs.

Optical images of the $CuInP_2S_6$, $CuScP_2S_6$, $AgInP_2S_6$, and $AgScP_2S_6$ single crystals are shown in **Figure 1b** and single crystal X-ray diffraction (XRD) patterns (**Figure 1c**) show narrow peaks from the (002) planes of the crystals, attesting to the high quality of our materials. To characterize them optically, we first measured over a dozen UV-Vis reflectance curves from different spots on each crystal and converted the averaged reflectance spectra (**Figure S1**) into Tauc plots using the Kubelka–Munk function[11] (see Experimental for more details). We estimated the bandgaps of the four materials by measuring the tangents to the curves in the Tauc plot, as shown in **Figure 1d**. All four MCPs exhibit direct band gaps ranging from 2.6 – 2.8 eV, consistent with previously reported values.[22–25] Considering the energy band model discussed above and the wide bandgaps of these materials, the choice of a high energy DUV laser (248.6 nm/5 eV) that can pump electrons well above the LUMO level and deep into the conduction band is justified.

**Figures 2a-2d** show the resulting room temperature PL emission spectra from $CuInP_2S_6$, $CuScP_2S_6$, $AgInP_2S_6$, and $AgScP_2S_6$. Each spectrum in **Figure 2** is an average of scans collected from at least 6 different spots on the corresponding bulk crystals and exhibits a number of features that are worth discussing. First, even though the PL emission curves are broad (spanning over 350 nm) for all the crystals, the bands are structured with multiple peaks contributing to the overall spectrum. We performed curve fitting using Lorentzian peaks and revealed at least 6 deconvoluted peaks in $CuInP_2S_6$ (labeled $P_1$ – $P_6$ in **Figure 2a**) and $AgInP_2S_6$ (**Figure 2b**), 7 peaks in $AgScP_2S_6$ (**Figure 2d**), and 8 peaks in $CuScP_2S_6$ (**Figure 2c**). The fitted peaks are shown in each panel of **Figure 2**, along with the overall fit (solid curves) overlaid on top of the raw data (empty data points). Also shown in **Figures 2a** – **2d** are the measured band gaps (dashed vertical lines). Note that, while we show the fits to the average spectra collected from each material, curve fitting each spectrum and yielded similar results. **Figure S2** shows the results of the fitting for 6 spectra from CuInP2S6. The corresponding fitted peak energies (in eV) and the standard errors (in meV) are listed in **Tables S1** and **S2**.

To understand the origin of these PL emission peaks, we turn back to the energy band model. As described above, the metal ions in the monometallic MCPs have partially filled *d* orbitals which contribute to their PL emission spectra. However, the situation is different in the case of the bimetallic MCPs. For example, in $CuInP_2S_6$, $Cu^+$ has completely filled *d* orbitals, which mix heavily with the S 3*p* orbitals and raise the energy of the HOMO levels.[26] Similarly, $In^{3+}$ also has a filled *d* orbital, but the empty 5*s* and 5*p* orbitals form the conduction band levels, with the lowest levels (LUMO) composed of mixed In 5*s* and S 3*p* states.[26,27] These energy levels are depicted schematically in **Figure 3**, which shows a modified version of the energy band diagram developed for the monometallic MCPs.[4,13,14]

The 5 eV DUV photoexcitation excites electrons into the higher energy levels of the $In^{3+}$ ions. The majority of the excited electrons then undergo non-radiative relaxation down to the LUMO levels, followed by radiative PL emission. Considering that the band gap of $CuInP_2S_6$ is around 2.8 eV (**Figure 2d**), we tentatively attribute the highest intensity fitted peaks $P_2$ and $P_3$ to band edge emissions. The corresponding optical transitions responsible for these two peaks are indicated by the vertical arrows in **Figure 3**. The higher energy peaks ($P_4$, $P_5$ and $P_6$ in **Figure 2a**) can be attributed to excited state PL emission from the highest energy levels populated by the photoexcited electrons following DUV excitation. These emissions have a lower probability compared to the band edge emission, which explains their lower intensities. The lowest energy $P_1$ peak around 2.2 eV likely corresponds to the defect emission peak that has been reported previously in several MCPs.[22,28–34] A prior theoretical study[35] reported the formation energy of sulfur vacancies in $CuInP_2S_6$ to be between 0.8 – 1 eV. This value is smaller than the formation energy for S vacancies in $MoS_2$ (2.35 eV)[36], suggesting that the prevalence of chalcogen vacancies is the highest in these materials. We have also reported a new mode in the Raman spectrum of thin exfoliated $CuInP_2S_6$ flakes due to S vacancies.[37] Interestingly, our DFT calculations showed that this new Raman mode appeared for oxidized vacancies. So, it is possible that oxidized vacancies can also be present in the case of Cu, In or P vacancies. Indeed, a recent study reported sub-band gap emission around 2 eV in Cu-deficient $CuInP_2S_6$[34]. Based on these findings, we tentatively assign the 2.2 eV peak to emission from oxidized vacancies in these materials, with the emission energy (2 to 2.2 eV) depending on the type of cation or anion vacancy. The sub-gap emission is shown schematically in **Figure 3** using a dotted line to depict states defect within the band gap of $CuInP_2S_6$.

We note that PL emission (under 375 nm/3.3 eV excitation) centered around 2.8 eV (similar to our measurement) was reported previously from $CuInP_2S_6$, but the emission spectrum exhibited a single broad peak.[38] The multi-peak band observed in our measurements is likely due to our higher excitation energy (5 eV), which produces emission from higher energy states together with band edge emission. Further insights into the origin of these peaks can be gained by studying the band structures of these materials. Oliveira *et al.*[25] reported the calculated band structures of $AgScP_2S_6$ and $CuScP_2S_6$, which share similar high density of states in the conduction band. The band structures of these two compounds is very similar to that of ternary MCPs such as $MnPS_3$[39], which formed the basis for the energy band model described in **Figure 3**. Based on these similarities, it is reasonable to assume that the high energy DUV transitions in the quaternary MCPs follow similar kinds of transitions upon optical excitation as the ternary MCPs.

The emission spectrum from $AgInP_2S_6$ (**Figure 2b**) has a similar shape and energy (~2.9 eV) as the emission from $CuInP_2S_6$. This similarities between the two spectra presented in **Figures 2a** and **2b** suggests that the PL from both $AgInP_2S_6$ and $CuInP_2S_6$ is related to the $In^{3+}$ ions rather than to the $Cu^+$ or $Ag^+$ ions. This is not surprising since both $Cu^+$ and $Ag^+$ have completely filled *d* orbitals, and, as mentioned above, these *d* orbitals hybridize heavily with the S 3*p* orbitals in both materials. Hence, the emission from both $AgInP_2S_6$ and $CuInP_2S_6$ arises from radiative decay from the In 5*s* LUMO levels.

Contrary to the PL emission from the In-containing MCPs, the PL from the Sc-containing MCPs shows, generally speaking, narrower, higher intensity, and more locally dominant emission peaks (**Figures 2c** and **2d**). In fact, the PL emission spectra from both $CuScP_2S_6$ (**Figure 2c**) and $AgScP_2S_6$ (**Figure 2d**) are dominated by emission peaks almost exactly matching the measured band gaps (~2.7 and 2.6, respectively), and thus exhibit an overall lower Stokes shift. The reason for the difference in the PL emission from the Sc-containing MCPs to the In-containing MCPs can be correlated with the orbital characteristics of the $In^{3+}$ and $Sc^{3+}$ ions. Similar to the case of $CuInP_2S_6$ and $AgInP_2S_6$, the $Cu^+$ and $Ag^+$ ions, with their filled *d* orbitals, hybridize heavily with the S 3*p* states in $CuScP_2S_6$ and $AgScP_2S_6$. The PL emission is therefore dominated by the $Sc^{3+}$ ions, whose empty 3*d* states constitute the HOMO levels in both materials.[25] The key distinction between the orbitals of the $In^{3+}$ and $Sc^{3+}$ ions is that the $Sc^{3+}$ 3*d* states undergo octahedral crystal field splitting into $e_g$ and $t_{2g}$ levels. These states have a smaller spatial overlap with the S 3*p* orbital states and are therefore highly localized. In contrast, the $In^{3+}$ 5*s* states are more delocalized, with a greater spatial overlap with the S 3*p* orbitals.[27] This difference between the orbitals of $In^{3+}$ and $Sc^{3+}$ is the primary reason for the broader (narrower) PL emission bands in the In-containing (Sc-containing) MCPs. A second reason for the broader emission in $CuInP_2S_6$ and $AgInP_2S_6$ could be attributed to greater electron-phonon coupling. Indeed, a high electron-phonon coupling-induced self-trapped exciton emission has recently been reported in $CuInP_2S_6$.[34] This emission was broad, occurring around 2 eV (large Stokes shift of around 0.8 eV), and was attributed to Cu vacancies. Meanwhile, the narrower PL emission from the localized $Sc^{3+}$ 3*d* states bears a slight resemblance to the narrow low-temperature *d-d* emission that has been reported in $NiPS_3$ and $MnPS_3$,[40] although the mixing between the $Sc^{3+}$ 3*d* states and the S 3*p* states broadens the emission from $CuScP_2S_6$ and $AgScP_2S_6$.

To gain further insights into the DUV emission behavior, we collected laser energy-dependent (0.2 – 4.3 μJ) and temperature-dependent (85 K to 298 K) spectra. **Figure 4a** shows the dependence of the PL emission intensity in $CuInP_2S_6$ on the incident laser pulse energy. The emission intensities ($I$) are related to the laser pulse energy ($P$) through a power law equation of the form $I \propto P^n$, where $n$ is typically around 1 for one-photon absorption/emission and is less than 1 in the case of defect emission (the emission from the limited number of defect sites saturates at high incident laser fluences). We measured the laser energy dependence of the sub-peak at 2.6 eV (peak $P_2$ in **Figure 2a**, corresponding to band edge emission), which exhibits a linear exponent ($n \approx 1$). This confirms that the observed emission corresponds to one-photon excitation-induced recombination. On the other hand, the emission of the peak at 2.2 eV ($P_1$ in **Figure 1a**) exhibits a clear sub-linear power dependence ($n \approx 0.7$), confirming its assignment to defect emission and in accord with previous reports.[22,28,29,32,33] We tentatively assign this peak to emission from sub-gap states created by chalcogen vacancies, which are ubiquitous in all 2D metal chalcogenides due to their low formation energies.[35,41,42]

The temperature-dependent data present some interesting trends. **Figure 4b** shows the PL emission spectra from $CuInP_2S_6$ collected between 85 K and 296 K. As expected for excitonic band edge emission, the intensity increases upon cooling due to a suppression of non-radiative (thermal) quenching pathways. Furthermore, the emission blue shifts in energy and narrows with decreasing temperature. The blue shift of the PL emission occurs due to an increase in the band gap with decreasing temperature; the narrowing of the linewidth can be attributed to a suppression of non-radiative (phonon-assisted) emission pathways. The blue shift and decrease in linewidth can be seen clearly in **Figure 4c**, which plots the energy (left axis) and width (right axis) of peak $P_3$. Between 296 K and 85 K, the PL emission blue shifts by around 48 meV and the peak width decreases by around 240 meV. Curiously, upon cooling, the relative intensities of the high energy peaks ($P_1$ and $P_2$, at ~3.5 and 3.9 eV, respectively) within the PL emission band increase more than the intensity of the band edge emission. A similar trend can be observed in $CuScP_2S_6$ (**Figure S3a**), hinting that these high energy transitions are not specific to the metal cations in the MCP lattice. We also measured the PL emission of a monometallic MCP, $MnPS_3$, whose band gap is similar (~3 eV)[43] to that of the bimetallic MCPs studied here, and again observed an increase in intensity of the higher energy emission peaks (**Figure S3b**). These trends are universal to the MCPs regardless of cation composition, and confirm that the high energy emission peaks are intrinsic to the $P_2S_6$ framework of the MCPs. The 5 eV photons from our DUV laser excite electrons from deep within the valence band to the high energy P-P and P-S antibonding orbitals. At 298 K, some of these electrons decay non-radiatively down to the band edge,[44] hence the high energy emission is less intense than the band edge emission. However, the freezing out of phonon modes at 85 K suppresses the non-radiative decay pathways,[45] causing the high energy emission to be brighter than the band edge emission at low temperatures.

## Conclusions

We studied the PL emission from $CuInP_2S_6$, $AgInP_2S_6$, $AgScP_2S_6$, and $CuScP_2S_6$ using 5 eV DUV photoexcitation. At room temperature, we observed broad and structured emission bands which contain several peaks corresponding to band edge emission (between 2.6 and 2.9 eV), along with PL emission from high energy (3.1 – 3.5 eV) and defect states (~2.2 eV). The linear laser power dependence of the band edge emission peaks attested to the excitonic nature of the PL, while the sub-linear laser power dependence of the low energy peak ~2.2 eV proved its source to be lattice defects. A comparison between the shapes of the PL emission bands revealed a strong dependence on the trivalent $In^{3+}$ and $Sc^{3+}$ ions, which we explained on the basis of their orbital characters. Our results revealed the rich photophysics that can be produced using high energy photoexcitation in the bimetallic MCPs, and show how the PL emission can be tuned by swapping the metal cations in the lattice.

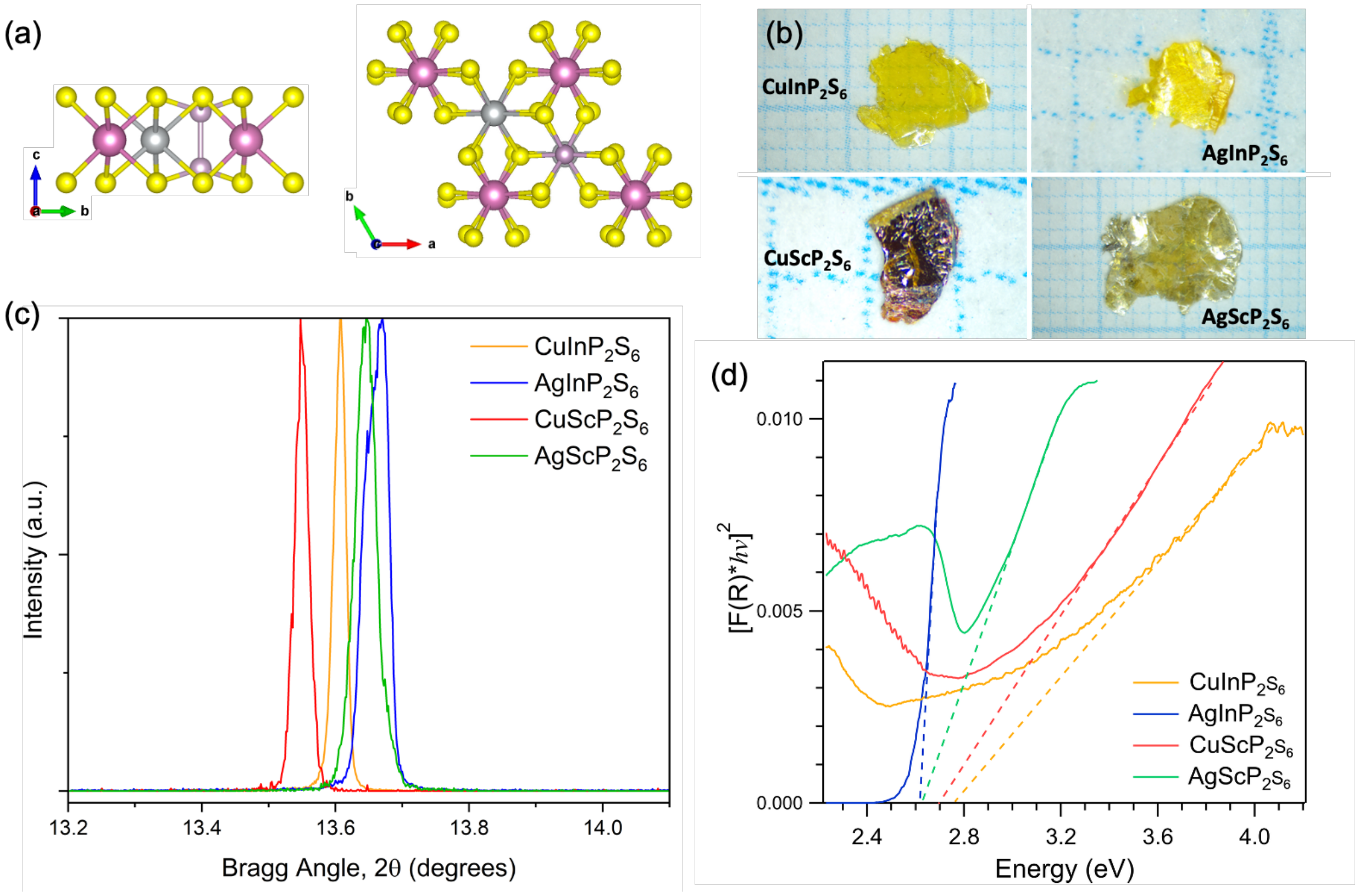

**Figure 1**. (a) Schematic view of the side (left) and top (right) of the $M_1M_2P_2X_6$ lattice. (b) Optical images of $CuInP_2S_6$, $AgInP_2S_6$, $CuScP_2S_6$ and $AgInP_2S_6$ single crystals with varying thicknesses, laid out on 1 mm graph paper. (c) XRD patterns showing the (002) reflections off a freshly cleaved lateral face of the single crystals. (d) Tauc plot obtained from the reflectance spectra. The band gaps were estimated from the tangents (straight dashed lines) to the curves.

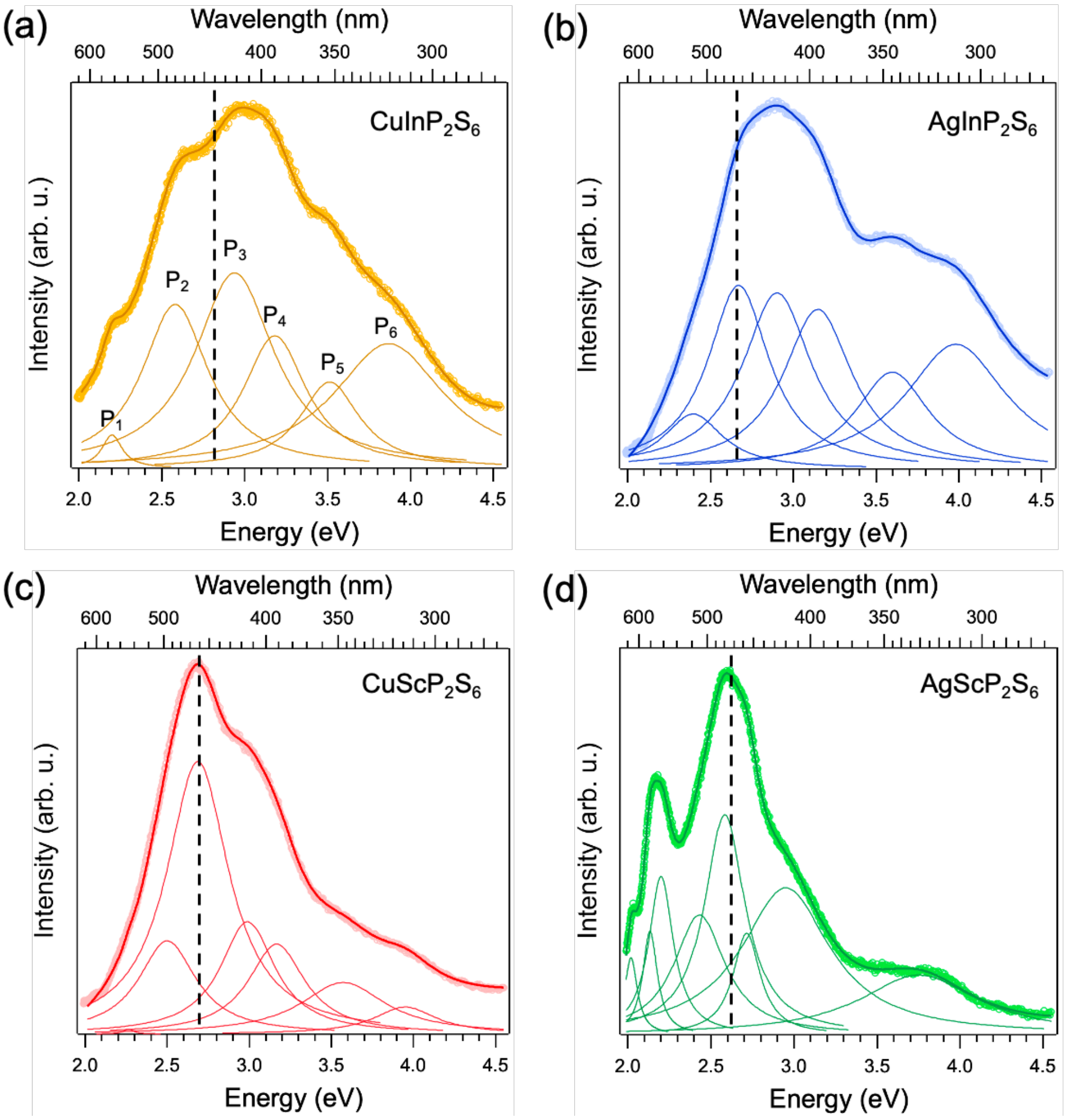

**Figure 2**. Room temperature DUV PL emission spectra from (a) $CuInP_2S_6$, (b) $AgInP_2S_6$, (c) $CuScP_2S_6$ and (d) $AgScP_2S_6$ single crystals. The spectral lineshape has been deconvoluted with Lorentzian peaks, with the overall fit (solid trace) overlaid on to the raw data points (empty circles). The dashed vertical lines indicate the measured band gaps of each MCP.

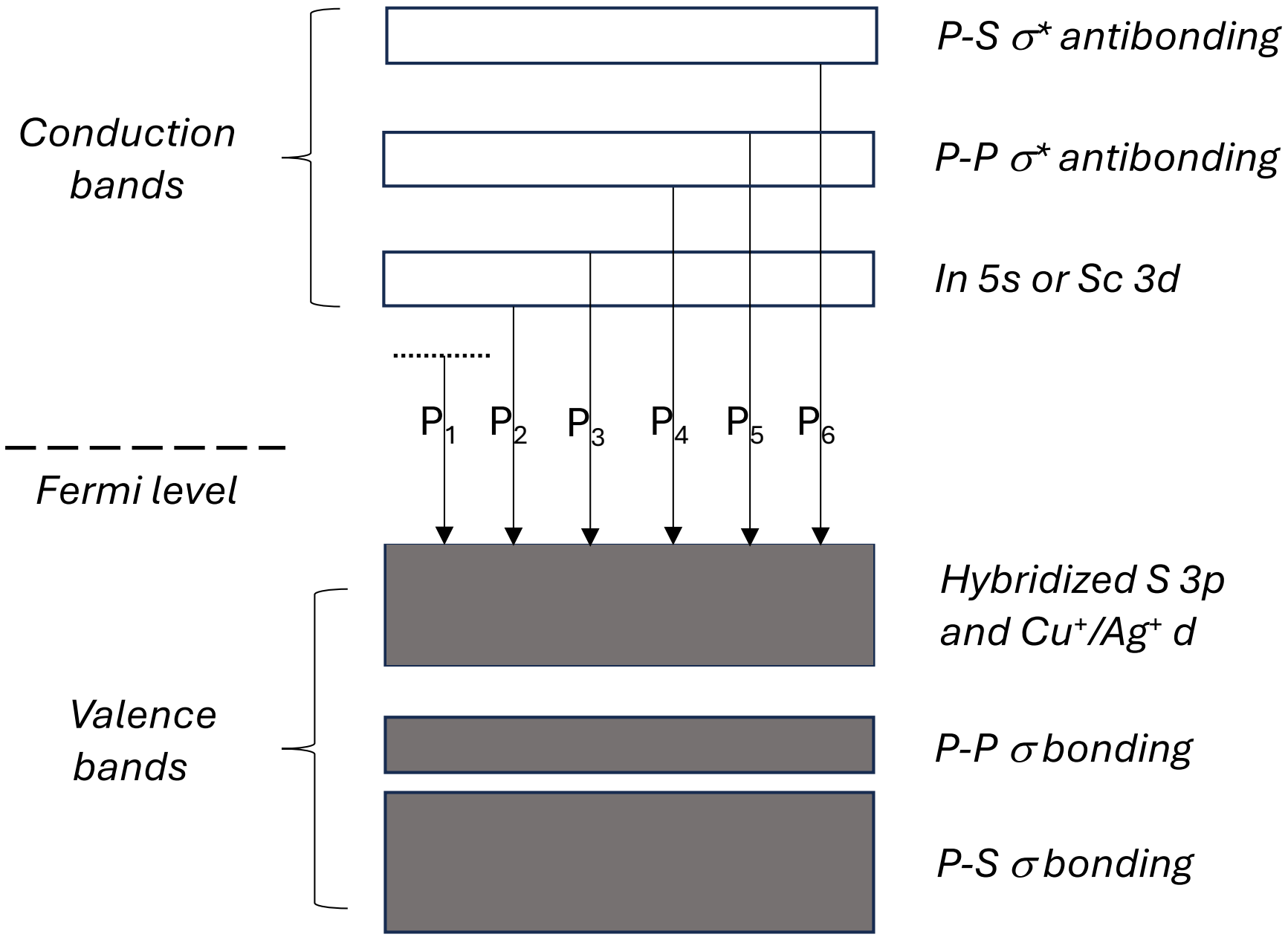

**Figure 3**. Energy band model for $M1M2P_2S_6$ (M1 = $Cu^+$, $Ag^+$; M2 = $In^{3+}$, $Sc^{3+}$). The arrows show the possible transitions responsible for the 6 peaks in the PL emission band in $CuInP_2S_6$, as described in the text.

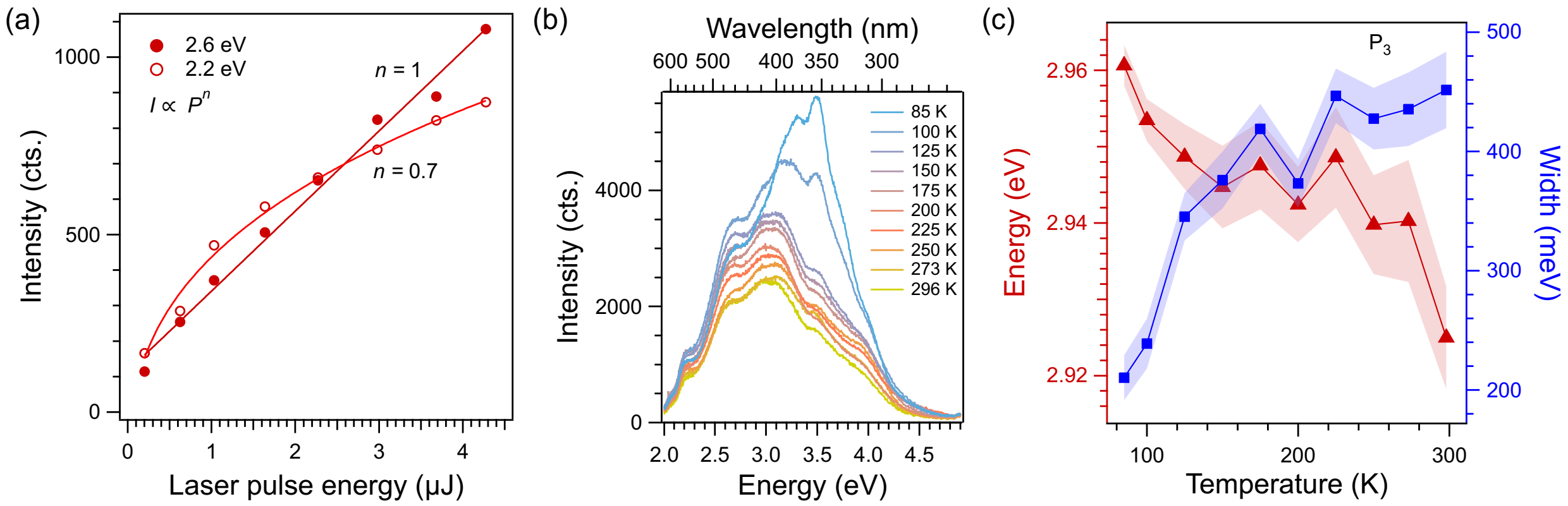

**Figure 4**. (a) Power- and (b) temperature-dependence of the PL emission from $CuInP_2S_6$. (c) Temperature-dependence of emission energy and width of peak $P_3$ in $CuInP_2S_6$.

## Author contributions

R.R.: Investigation, formal analysis, writing-original draft; R.P.S.: investigation, writing – review and editing; M.A.S.: investigation, writing – review and editing

## Conflicts of Interest

The authors declare no conflict of interest.

## Data Availability

All data needed to support the conclusions in the paper are presented in the manuscript and the electronic Supporting Information. Additional data related to this paper may be requested from the corresponding author upon request.

## Acknowledgements

This work was financially supported by the U.S. Air Force Office of Scientific Research LRIR Grant No. RX26COR010.